\documentclass[letter]{aa}  

\usepackage{graphicx}
\usepackage[colorlinks]{hyperref}
\hypersetup{citecolor={blue}}
\usepackage{txfonts}
\usepackage{float} 

\begin{document}

   \title{Young stars at the edge of the Galactic centre}


\author{
    F. Nogueras-Lara\inst{1}
    \and
    K. Fiteni\inst{2,3}
    \and
    Z.-X. Feng\inst{2}
    \and
    J. M. Gavilán\inst{1}
    \and
    M. Álvarez-Santiago\inst{1}
    \and
    Á. Martínez-Arranz\inst{1}
    \and
    L. Bravo Ferres\inst{1}
    \and
    M. C. Sormani\inst{2}
}

\institute{
    Instituto de Astrofísica de Andalucía (IAA-CSIC),
    Glorieta de la Astronomía s/n,
    E-18008 Granada, Spain
    \email{fnogueras@iaa.es}
    \and
    Como Lake centre for AstroPhysics (CLAP), DiSAT,
    Università dell'Insubria,
    Via Valleggio 11, 22100 Como, Italy
    \and
    Institute of Space Sciences \& Astronomy,
    University of Malta, Msida MSD 2080, Malta
}

   \date{}


\abstract{The origin and spatial distribution of young stars outside the known young massive clusters in the Galactic centre remain poorly constrained. We analysed the proper motions of 84 young stars and candidates, comparing them with field stars while accounting for observational biases and local extinction. The young stars exhibit systematically more positive longitudinal proper motions and a substantially narrower latitudinal proper motion distribution, revealing a kinematically distinct and dynamically colder population. Comparison with dynamical models of the nuclear stellar disc (NSD) and hydrodynamical simulations of the central molecular zone shows that the observed kinematics are consistent with those predicted for gas and young stars on the near side of the NSD. Our results indicate that young stars retain the kinematic imprint of their natal gas and that the bulk of our sample lies in the outer regions of the disc on its near side, providing new kinematic evidence for the ongoing inside-out growth of the NSD.}


   \maketitle%

\section{Introduction}

The Galactic centre is the Milky Way's most active star-forming region per unit volume \citep{Morris:1996vn,Barnes:2017ul,Henshaw:2022vl}, fuelled by gas that the Galactic bar drives into the central molecular zone \citep{Cole:2014aa,Sormani:2019aa,Tress:2020aa}. A large fraction of this star formation takes place in the nuclear stellar disc (NSD), a dense, rotating structure with radial and vertical scales of $\sim100$ and $\sim40$\,pc, respectively \citep{Launhardt:2002nx,gallego-cano2019,Sormani:2022wv}. The presence of an age gradient in the NSD suggests that the disc has grown by forming stars at progressively larger radii \citep{Nogueras-Lara:2023aa}, consistent with observations of nuclear stellar discs in nearby massive barred galaxies \citep{Gadotti:2020aa,Bittner:2020aa}. This inside-out growth scenario is consistent with the detection of young populations ($\sim10$--20\,Myr old, with masses of order $10^5\,$M$_\odot$) towards Sagittarius B1 and C, at opposite projected edges of the NSD \citep{Nogueras-Lara:2022ua,Nogueras-Lara:2024aa}.

The NSD has formed $\sim10^6\,$M$_\odot$ of stars over the past 30\,Myr \citep{Matsunaga:2011uq,Nogueras-Lara:2019ad}, and its two known young massive clusters, Arches and Quintuplet, contain only a small fraction of that mass \citep{Martinez-Arranz:2023aa}. Outside these clusters, several dozen young massive stars have been identified across the Galactic centre field \citep{Clark:2021up,Libralato:2021td,Feldmeier-Krause:2025aa}. Their distribution along the line of sight remains poorly constrained, leaving open whether they preferentially populate the outer NSD.

Extreme and spatially variable extinction, together with severe source crowding, makes individual stellar distances difficult to measure \citep{Schultheis:2009tg,Fritz:2011fk,Nogueras-Lara:2019aa,Nogueras-Lara:2026aa}. The distance distribution can be constrained statistically by exploiting the rotation of the NSD, which links longitudinal proper motions to position along the line of sight. Combining these motions with photometry and models provides a way to infer where the young stars lie within the disc \citep{Nogueras-Lara:2022aa,Nogueras-Lara:2026aa,Vasini:2026aa}.

\begin{figure*}
    \centering
    \includegraphics[width=\textwidth]{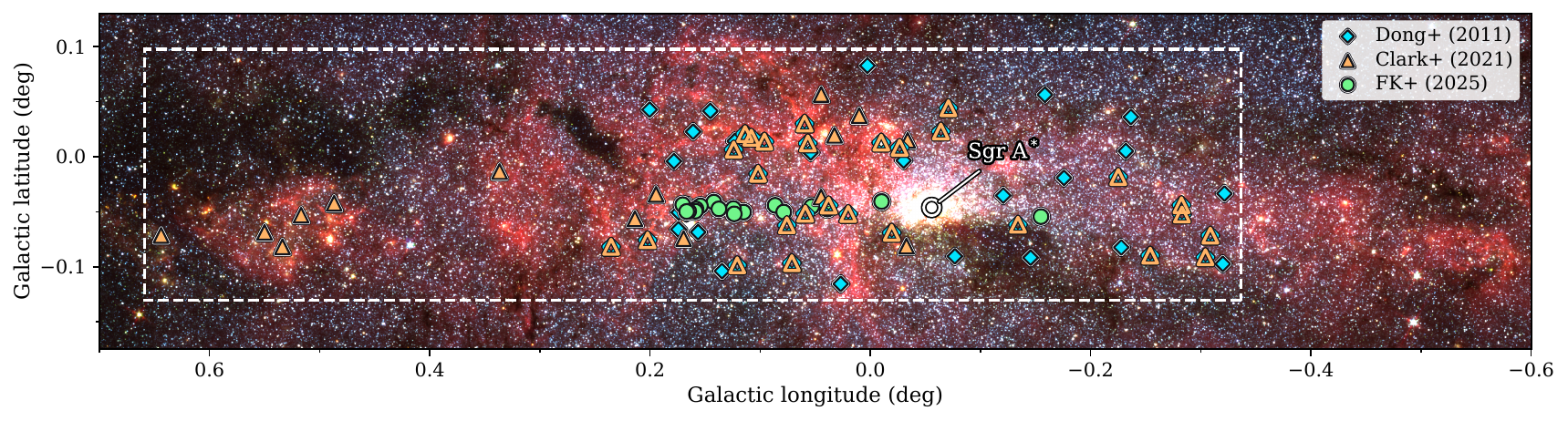}
    \caption{Young stars and candidates on a Spitzer/IRAC RGB image \citep{Stolovy:2006fk} (3.6, 4.5, and 5.8\,$\mu$m). Cyan diamonds, orange triangles, and green circles denote sources from \citet{Dong:2011ff}, \citet{Clark:2021up}, and \citet{Feldmeier-Krause:2025aa}, respectively. Overlapping open symbols indicate common sources. The white dashed rectangle defines the region used for the modelled $\mu_l^*$ distributions.}
    \label{fig:spatial_distribution}
\end{figure*}

In this Letter, we use VIRAC2 proper motions \citep{Smith_submitted} to compare young stars outside the known massive clusters with local field samples matched in magnitude and either extinction or colour. We use a dynamical model of the NSD and hydrodynamical simulations of the central molecular zone \citep{Sormani:2022wv,Feng:2026aa} to constrain the line-of-sight distribution of the young stars and test whether their kinematics resemble those of the gas. We then assess whether their spatial distribution supports ongoing inside-out growth of the NSD.

\section{Data}

We compiled a sample of known and candidate young stars towards the Galactic centre from three catalogues: the census of 83 apparently isolated massive stars spectroscopically identified by \citet{Clark:2021up} (their Table A.1), including sources from the literature; the primary list of 152 Paschen-$\alpha$ excess sources identified by \citet{Dong:2011ff} using HST observations; and the 78 hot star candidates identified by \citet{Feldmeier-Krause:2025aa} from visual inspection of $K$-band spectra and weak CO absorption features (their Tables E.4 and E.5). The catalogues partially overlap and have complementary selection criteria: Paschen-$\alpha$ excess favours massive stars with strong stellar winds, whereas selection based on weak CO absorption also allows the identification of hot stars without prominent emission lines.

We obtained near-infrared $JHK_s$ photometry and proper motions for the young stars by cross-matching each catalogue with VIRAC2 \citep{Smith_submitted}. After correcting for potential systematic astrometric offsets, we adopted a maximum matching radius of $\sim0.6\arcsec$, accounting for the angular resolution of the seeing-limited VIRAC2 data. We retained sources with proper motion uncertainties smaller than 1\,mas\,yr$^{-1}$ in both equatorial components. We transformed their proper motions into Galactic coordinates and corrected for the apparent motion of Sgr~A$^*$ by adding 6.396 and 0.239\,mas\,yr$^{-1}$ to the longitudinal and latitudinal components, respectively \citep{Gordon:2023aa}. 

We applied a colour cut of $H-K_s>1$\,mag to minimise foreground contamination \citep{Dong:2012fk,Clark:2021up,Feldmeier-Krause:2025aa}. To reduce contamination from the more centrally concentrated nuclear star cluster, we also excluded sources within $2.2\arcmin$ of Sgr~A$^*$, approximately the cluster's effective radius ($\sim5$\,pc; e.g. \citealt{gallego-cano2019}).

\begin{figure}
    \centering
    \includegraphics[width=0.9\columnwidth]{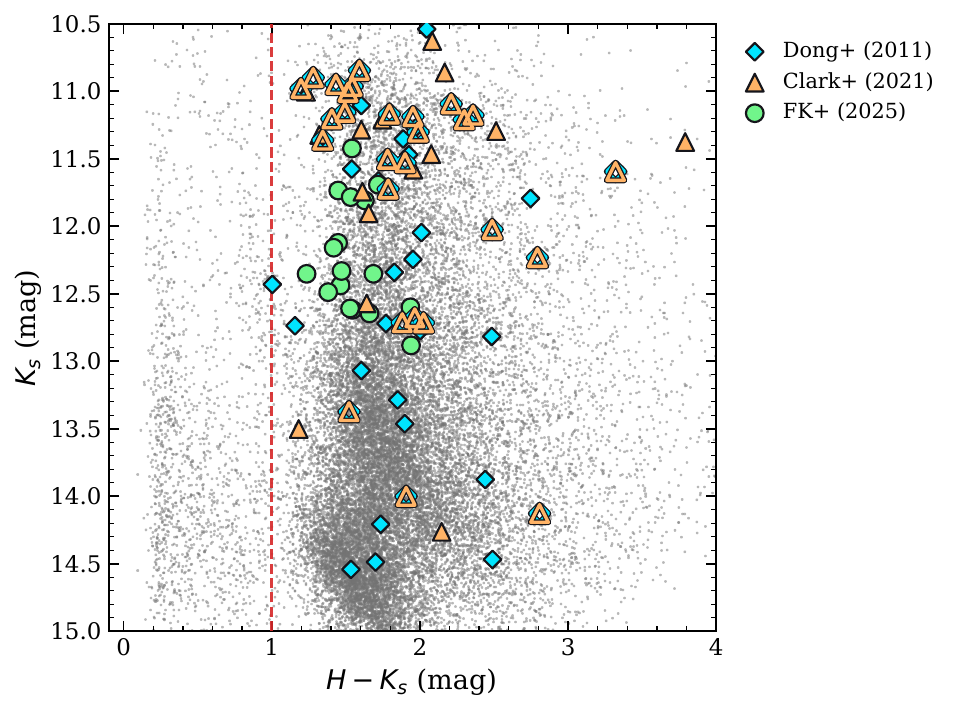}
    \caption{Colour--magnitude diagram of the selected young stars and candidates. Symbols and colours are as in Fig.~\ref{fig:spatial_distribution}. Grey dots represent a random subset of VIRAC2 field stars within the spatial limits of our sample and with proper motion uncertainties smaller than 1\,mas\,yr$^{-1}$ in both equatorial components. The red dashed line indicates the colour cut adopted to minimise foreground contamination.}
    \label{fig:CMD_young}
\end{figure}

We analysed the three samples separately and combined them by removing duplicated sources within $0.6\arcsec$, yielding 84 distinct sources (Fig.~\ref{fig:spatial_distribution}). Figure~\ref{fig:CMD_young} shows their colour--magnitude diagram compared with that of VIRAC2 field stars within the same spatial limits and satisfying the same proper motion uncertainty criterion. The selected young stars span a broad range of colours and magnitudes. The sample is spatially incomplete due to the different coverage and selection criteria of the catalogues and the lack of VIRAC2 proper motions for some bright young stars, particularly towards the western edge of the NSD, likely due to saturation in the VVV data \citep{Smith_submitted}. However, a complete census is not required to characterise the kinematics of the selected young stars, as we do not aim to quantify their spatial density.

\section{Kinematics of the young stars}

\subsection{Control samples}
\label{sec:control_samples}

To compare the kinematics of the young stars with those of the underlying stellar population, we matched each young star to VIRAC2 field stars with similar observed $K_s$ magnitudes and $H-K_s$ colours. This ensures that the controls and targets sample the same magnitude- and colour-dependent completeness regime. Young and evolved stars can have different intrinsic colours, so similar observed colours can correspond to different extinctions. Hence, we also assessed the effect of extinction on the kinematic comparison by constructing a separate set of controls matched in observed $K_s$ magnitude and local extinction ($A_{K_s}$). We allowed maximum differences of 0.75\,mag in $K_s$ and 0.4\,mag in either $H-K_s$ or $A_{K_s}$.

For both approaches, we selected potential controls at angular separations of 15--120\arcsec from each young star and applied the same colour, proper motion uncertainty, and nuclear star cluster exclusion criteria as for the young sample. We also excluded field stars within 5\arcsec of any young star in the sample to minimise contamination by unidentified young stars.

We estimated local $K_s$-band extinction from VIRAC2 reference stars using the method of \citet{Nogueras-Lara:2021wj}. We selected stars with $1.0<H-K_s<3.0$\,mag and $13.75<K_s<16.75$\,mag to sample the red clump region of the colour--magnitude diagram. We converted their colour excesses to $A_{K_s}$ using an intrinsic colour of $(H-K_s)_0=0.10$\,mag \citep{Nogueras-Lara:2021wj} and an extinction ratio of $A_H/A_{K_s}=1.84$ \citep{Nogueras-Lara:2020aa}. For each young star and potential control star, we combined the extinction estimates of the five nearest reference stars within angular separations of $0.5$--$20\arcsec$, weighting them by the inverse square of their angular separation.

For each matching approach, we performed 3000 Monte Carlo realisations, randomly selecting one control star per young star with a probability weighted by spatial proximity and similarity in magnitude and either colour or local extinction. Both approaches yielded suitable controls for all 84 young stars without reusing control stars within individual realisations.

\subsection{Kinematic comparison}

\begin{figure}
    \centering
    \includegraphics[width=0.9\columnwidth]{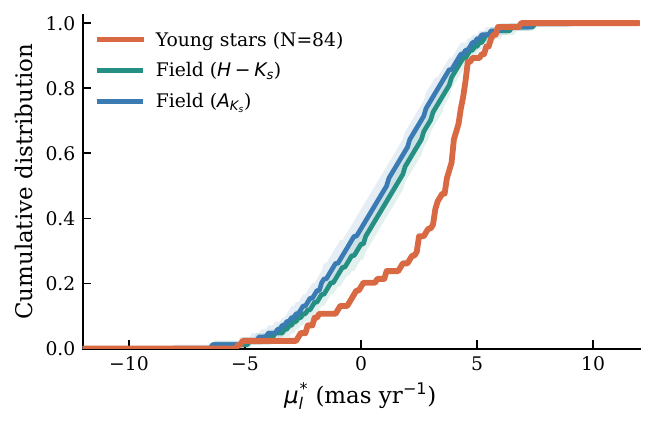}
    \caption{Cumulative $\mu_l^*$ distributions of young stars (orange) and controls matched in position, $K_s$, and either $H-K_s$ (green) or $A_{K_s}$ (blue). Control curves and shaded bands show the pointwise medians and $1\sigma$-equivalent intervals from 3000 Monte Carlo realisations.}
    \label{fig:mu_l_cumulative}
\end{figure}

Longitudinal proper motions are sensitive to NSD rotation and to the distribution of stars along the line of sight. The $\mu_l^*$ distribution of the young stars is shifted towards more positive values relative to both control samples (Fig.~\ref{fig:mu_l_cumulative}). Accounting for individual proper motion uncertainties and bootstrapping the matched pairs, we find mean young-minus-field offsets of $1.43^{+0.50}_{-0.49}$ and $1.81^{+0.55}_{-0.52}$\,mas\,yr$^{-1}$ for the colour- and extinction-matched controls, respectively, with $1\sigma$-equivalent uncertainties.

\begin{figure}
    \centering
    \includegraphics[width=0.9\columnwidth]{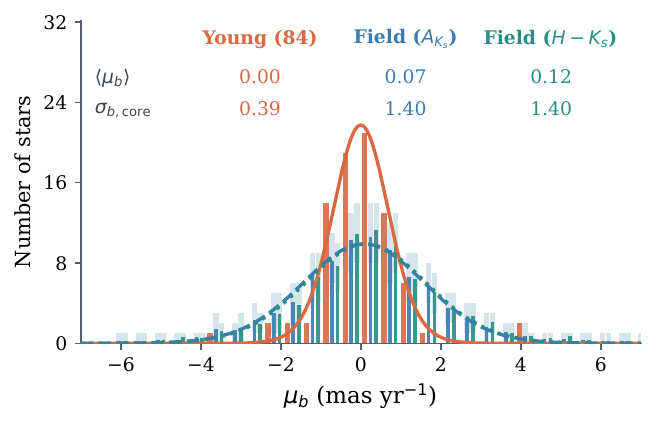}
    \caption{$\mu_b$ distributions of young stars and controls (colours as in Fig.~\ref{fig:mu_l_cumulative}). Control histograms and bands show the means and 16th--84th percentile ranges across realisations. Histograms include all stars. Curves show Gaussian fits after a single $2\sigma$ clipping, convolved with individual proper motion uncertainties. Fitted means and core dispersions are in mas\,yr$^{-1}$.}
    \label{fig:mu_b_distribution}
\end{figure}

NSD rotation links $\mu_l^*$ to position along the line of sight, making the observed $\mu_l^*$ distribution sensitive to distance-dependent completeness. Thus, to test whether the young stars are dynamically colder than the field population, we compared their dispersions in $\mu_b$, which traces vertical motions and is less sensitive to this selection effect.

The young-star $\mu_b$ distribution has a narrower core centred at $0.00$\,mas\,yr$^{-1}$ (Fig.~\ref{fig:mu_b_distribution}). We fitted Gaussian models by maximum likelihood, accounting for individual proper motion uncertainties. To limit the influence of stars with large $|\mu_b|$, we applied a single pass of $2\sigma$ clipping to the young sample and to each control realisation. We obtained $\sigma_{b,\mathrm{core}}=0.39$\,mas\,yr$^{-1}$ for the young stars and 1.40\,mas\,yr$^{-1}$ for both controls. Paired bootstrap resampling confirms the lower core dispersion, and a non-parametric width measured without clipping also shows a narrower young-star distribution.

We tested the robustness of the comparison between the 84 young stars and their matched field controls by varying the matching tolerances in $K_s$, $H-K_s$, and $A_{K_s}$ and the photometric cuts used to select the extinction reference stars. In every configuration, the young stars had a more positive mean $\mu_l^*$ and a narrower central $\mu_b$ distribution than the controls. We also compared each catalogue subsample with its own field controls using the original matching criteria. All three subsamples showed the same trends under both matching schemes.

\section{Origin and line-of-sight distribution of young stars}
\label{sec:los_distribution}

\subsection{Theoretical models}

To interpret the observed longitudinal proper motions of the young stars, we compared their $\mu_l^*$ distribution with predictions for old stars, young stars, and gas. For the young stars and gas, we used the SNRad snapshot at $t\simeq191$~Myr from \citet{Feng:2026aa}. The simulations model the inner 5~kpc of the Milky Way with AREPO \citep{Springel:2010ab} in the barred potential of \citet{Hunter:2024aa}. They include gas self-gravity, non-equilibrium chemistry and cooling \citep{Glover:2012aa}, star formation, supernova feedback, ionising radiation \citep{Peter:2023aa}, and gas accretion onto Sgr~A$^*$ \citep{Petersson:2025aa}. The gas mass resolution is $20\,$M$_\odot$, reaching $\lesssim1\,$M$_\odot$ within the central $\sim50$~pc.

Stars form stochastically from Jeans-unresolved gas cells in converging flows at local potential minima, at a rate of $\epsilon_{\rm SF}M_{\rm cell}/t_{\rm ff}$ with $\epsilon_{\rm SF}=0.1$ \citep{Goller:2025aa,Tress:2026aa}. The stellar particles typically have masses of $10$--$1000\,$M$_\odot$. They inherit the positions and velocities of their parent gas cells and evolve collisionlessly.

For the old stars, we used an $N$-body realisation of the axisymmetric equilibrium NSD model of \citet{Sormani:2022wv}. We projected all three components assuming $R_0=8.2$~kpc and $z_\odot=12$~pc and computed proper motions in the Sgr~A$^*$ rest frame. We restricted the comparison to the white dashed rectangle in Fig.~\ref{fig:spatial_distribution}, including all stars formed during the simulation that fell within this region.

We computed mass-weighted medians of $\mu_l^*$ in 20~pc distance bins over 8.00--8.40~kpc. For each model component, we retained bins containing at least 10\% of the mass of its most massive bin. We gave equal weight to all 84 observed stars when computing their median. We estimated standard errors from 3000 bootstrap realisations, retaining the original mass weights for model particles and cells. We considered the two medians compatible when their difference was within one combined standard error, obtained by adding their standard errors in quadrature.

\subsection{Spatial distribution and implications for NSD growth}

\begin{figure}
    \centering
    \includegraphics[width=0.875\columnwidth]{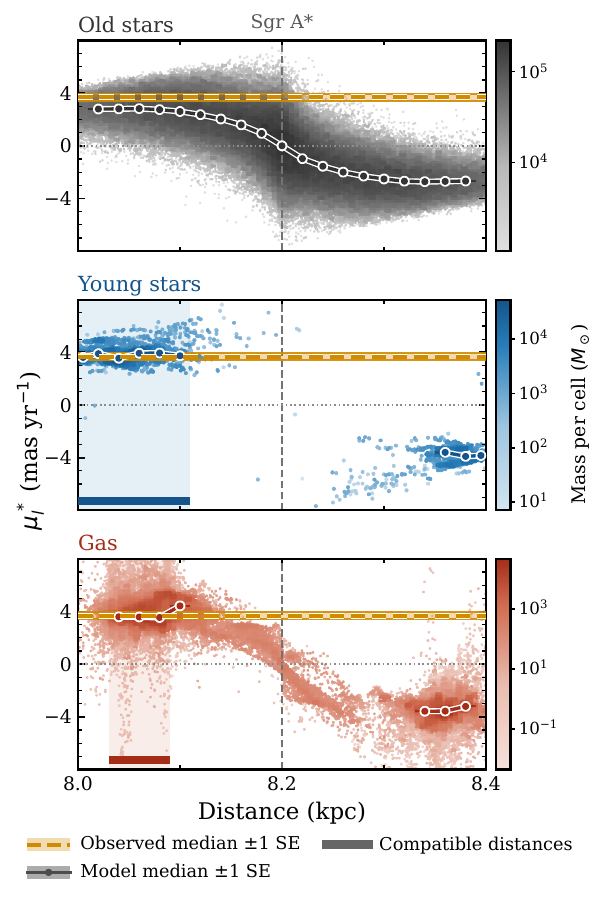}
    \caption{$\mu_l^*$ versus heliocentric distance for modelled old stars, young stars, and gas, colour-coded by particle or cell mass. Solid lines and bands show mass-weighted medians and standard errors for bins meeting the mass criterion. Orange dashed lines and bands show the observed median and its standard error. The vertical dashed line marks Sgr~A$^*$. Vertical bands and horizontal segments mark compatible distances.}
    \label{fig:PM_distance}
\end{figure}

NSD rotation links $\mu_l^*$ to position along the line of sight, allowing us to constrain the location of the young-star population statistically \citep{Nogueras-Lara:2026aa,Vasini:2026aa}. The observed median agrees with the modelled medians at 8.00--8.11~kpc for young stars and 8.03--8.09~kpc for gas, corresponding to 90--200~pc and 110--170~pc in front of Sgr~A$^*$, respectively (Fig.~\ref{fig:PM_distance}). The old-star model yields no compatible distances.

We tested six bin widths (10--40~pc), two grids for each width, and three minimum bin masses (5, 10, and 20\% of the peak bin mass). In all 36 configurations, the compatible distance ranges for young stars and gas overlap on the near side of the NSD, and the old-star model yields no compatible distances. The agreement with the gas and the lower central $\mu_b$ dispersion of the young stars suggest that they retain the kinematic imprint of their parent gas.

Although high extinction favours detections on the near side of the NSD, the fraction of stars with $\mu_l^*$ values typical of the central regions is lower in the young sample than in either control sample after accounting for photometric selection and local extinction (Sect.~\ref{sec:control_samples}, Fig.~\ref{fig:mu_l_cumulative}). This supports the model-based inference that young stars preferentially populate the outer NSD. Together with the NSD age gradient and the young populations towards Sagittarius B1 and C, at opposite projected edges of the disc, these results provide kinematic evidence for inside-out growth \citep{Nogueras-Lara:2022ua,Nogueras-Lara:2023aa,Nogueras-Lara:2024aa}.

\section{Conclusions}

Young stars outside the known young massive clusters in the Galactic centre constitute a kinematically distinct and dynamically colder population than the underlying field stars. Their longitudinal proper motions are consistent with those of the gas and newly formed stars in hydrodynamical simulations, suggesting that they still retain the kinematic imprint of their parent gas. Although extinction favours the detection of young stars on the near side of the NSD, their kinematic differences with respect to the field stars cannot be fully explained by the extinction-related selection effects considered in this work. Our results suggest that young stars preferentially populate the outer regions of the NSD, providing independent kinematic evidence for its ongoing inside-out growth.

\begin{acknowledgements}
  
F.N.-L. gratefully acknowledges financial support from the Ramón y Cajal programme (grant RYC2023-044924-I), funded by MICIU/AEI/10.13039/501100011033 and the European Social Fund Plus (ESF+). F.N.-L., M.A-S., L.B.F., J.M.G., and A.M.-A. gratefully acknowledge financial support from project PID2024-162148NA-I00, funded by MICIU/AEI/10.13039/501100011033 and ERDF/EU, and from the Severo Ochoa Centre of Excellence grant CEX2021-001131-S, funded by MCIN/AEI/10.13039/501100011033. MCS, ZF, and KF acknowledge financial support from the European Research Council under the ERC Starting Grant “GalFlow” (grant 101116226). MCS further acknowledges financial support from the Fondazione Cariplo under the grant ERC attrattivit\`{a} n. 2023-3014. ZF and MCS are grateful for computing resources provided by the State of Baden-W\"{u}rttemberg and DFG in bwHPC through grants INST 35/1597-1 FUGG and 455787709, and also for data storage at SDS@hd supported through grants INST 35/1803-1 FUGG and INST 35/1804-1 LAGG.

\end{acknowledgements}

\bibliography{BibGC.bib}
\end{document}